\documentclass[preprintnumbers,article,amsmath,amssymb,floatfix,10pt,prd,onecolumn,superscriptaddress,nofootinbib]{revtex4-2}

\usepackage{titlesec}
\usepackage[toc]{appendix}
\usepackage{caption}
\titleformat*{\section}{\LARGE\bfseries}
\titleformat*{\subsection}{\Large\bfseries}
\titleformat*{\subsubsection}{\large\bfseries}
\titleformat*{\paragraph}{\large\bfseries}
\titleformat*{\subparagraph}{\large\bfseries}
\usepackage{bm}
\usepackage{amsfonts}
\usepackage{latexsym}
\usepackage{graphicx}
\usepackage{amsmath}
\usepackage{palatino}
\usepackage{mathpazo}
\usepackage{textcomp}
\usepackage{float}
\usepackage{booktabs}
\usepackage{dcolumn}
\usepackage{ragged2e}
\usepackage{hyperref}
\hypersetup{colorlinks,citecolor=blue}
\hypersetup{colorlinks=true,linkcolor=blue,filecolor=magenta,    urlcolor=blue}
\usepackage{amsthm}
\usepackage{xcolor}
\usepackage{orcidlink}
\usepackage{epsfig}
\usepackage{subcaption}
\usepackage{commath}
\usepackage{cancel, ulem}
\usepackage[utf8]{inputenc}
\usepackage{multirow}
\usepackage{tablefootnote} 
\newcommand{\m}{\mathring}
\usepackage{booktabs}
\def\jnl@style{\it}
\def\aaref@jnl#1{{\jnl@style#1}}

\def\aaref@jnl#1{{\jnl@style#1}}

\def\aj{\aaref@jnl{AJ}}                   
\def\apj{\aaref@jnl{ApJ}}                 
\def\apjl{\aaref@jnl{ApJ}}                
\def\apjs{\aaref@jnl{ApJS}}               
\def\apss{\aaref@jnl{Ap\&SS}}             
\def\aap{\aaref@jnl{A\&A}}                
\def\aapr{\aaref@jnl{A\&A~Rev.}}          
\def\aaps{\aaref@jnl{A\&AS}}              
\def\mnras{\aaref@jnl{Mon.~Not.~Roy.~Astron.~Soc.}}             
\def\prd{\aaref@jnl{Phys.~Rev.~D}}        
\def\prc{\aaref@jnl{Phys.~Rev.~C}}  
\def\prl{\aaref@jnl{Phys.~Rev.~Lett.}}    
\def\qjras{\aaref@jnl{QJRAS}}             
\def\skytel{\aaref@jnl{S\&T}}             
\def\ssr{\aaref@jnl{Space~Sci.~Rev.}}     
\def\zap{\aaref@jnl{ZAp}}                 
\def\nat{\aaref@jnl{Nature}}              
\def\aplett{\aaref@jnl{Astrophys.~Lett.}} 
\def\apspr{\aaref@jnl{Astrophys.~Space~Phys.~Res.}} 
\def\physrep{\aaref@jnl{Phys.~Rep.}}      
\def\physscr{\aaref@jnl{Phys.~Scr}}       
\def\commat{\aaref@jnl{Comm.~Math.~Phys.}}              
\def\science{\aaref@jnl{Science}}               
\def\cqg{\aaref@jnl{Classical Quant.~Grav.}}            
\def\jpcs{\aaref@jnl{JPCS}}                                     
\def\ijmpd{\aaref@jnl{Int.~J.~Mod.~Phys.~D}}                    
\def\grg{\aaref@jnl{Gen.~Relat.~Gravit.}}               
\def\rpp{\aaref@jnl{Rep.~Prog.~Phys.}}          
\def\npa{\aaref@jnl{Nucl.~Phys.~A}}        
\def\lrr{\aaref@jnl{Living Rev.~Rel.}}                   
\def\jcap{\aaref@jnl{J.~Cosmology Astropart.~Phys.}}    
\def\rmp{\aaref@jnl{Rev.~Mod.~Phys.}}   
\def\epjc{\aaref@jnl{Eur.~Phys.~J.~C}} 
\def\plb{\aaref@jnl{~Phy.~Lett.~B}} 
\def\mpla{\aaref@jnl{Mod.~Phy.~Lett.~A}} 
\def\arxiv{\aaref@jnl{arxiv.org}}

\allowdisplaybreaks[1]
\renewcommand{\arraystretch}{1.1}
\begin{document}

\title{How anisotropy alters the phase portraits of scalar-non-metricity gravity?
}
\author{Nur Aisyah Ibrahim
}
\email{u2001628@siswa.um.edu.my}
\affiliation{Institute of Mathematical Sciences, Faculty of Science, Universiti Malaya, 50603 Kuala Lumpur, Malaysia}
\author{Ghulam Murtaza\orcidlink{0009-0002-6086-7346}}
\email{ghulammurtaza5014@gmail.com}
\affiliation{Department of Mathematical and Actuarial Sciences, Universiti Tunku Abdul Rahman, 43000 Cheras, Malaysia}
\author{Avik De\orcidlink{0000-0001-6475-3085}}
\email{avikde@um.edu.my}
\affiliation{Institute of Mathematical Sciences, Faculty of Science, Universiti Malaya, 50603 Kuala Lumpur, Malaysia}
\author{Tee-How Loo\orcidlink{0000-0003-4099-9843}}
\email{looth@um.edu.my}
\affiliation{Institute of Mathematical Sciences, Faculty of Science, Universiti Malaya, 50603 Kuala Lumpur, Malaysia}

\begin{abstract}
We investigate the cosmological dynamics of a scalar-tensor extension of symmetric teleparallel gravity in which a scalar field, endowed with an exponential potential, is non-minimally coupled to the non-metricity scalar through a power-law function. In a homogeneous but anisotropic Bianchi Type-I background, several different classes of compatible affine connections arise, each yielding a distinct cosmological scenario. Employing $H$-normalized dimensionless variables and Poincar\'e compactification, we carry out a global dynamical-systems analysis of two particular classes of connections, covering both the finite and asymptotic regimes. In both classes, the phase space supports a physically viable cosmic history: an early-time anisotropic, shear-dominated stiff epoch, a transient decelerating matter-like era, and a stable isotropic de~Sitter attractor that accounts for late-time acceleration. The critical points at infinity are predominantly unstable and are associated with Big Rip and Big Crunch singularities, together with additional matter-dominated decelerating states. Confronting these models with late-time probes and CMB anisotropy bounds will be essential to constrain the connection parameters and test their phenomenological viability.
\end{abstract}

\maketitle
\footnotetext{The research was supported by the Ministry of Higher Education (MoHE), through the Fundamental Research Grant Scheme (FRGS/1/2023/STG07/UM/02/3, project no.: FP074-2023)}



\section{Introduction} 

The late-time accelerated expansion of the Universe is extensively supported by cosmological observations, including Type Ia Supernovae, Cosmic Microwave Background (CMB) anisotropies, and Baryon Acoustic Oscillations (BAO) \cite{Riess, Tegmark, Kowalski, Komatsu, karim, Lynch2024}. While General Relativity (GR) paired with a cosmological constant ($\Lambda$CDM) remains the standard cosmological model \cite{Brax:2017idh}, persistent theoretical and observational issues \cite{Riess,25,26,27,buchart,24,22} like the coincidence problem \cite{velten,zheng}, the Hubble tension ($H_0$) \cite{chudaykin,a1}, and discrepancies in matter clustering ($\sigma_8$) \cite{28,29} have driven interest in modified theories of gravity, which investigate geometrical degrees of freedom rather than the ad-hoc introduction of exotic dark energy \cite{Clifton2012, 43}. In this direction, the ``geometric trinity of gravity'' demonstrates that gravitational interactions can be equivalently attributed to curvature, torsion, or non-metricity \cite{trinity,Felice2010,6,heisen2024}. Departing from the standard Riemannian geometry of GR which relies on the torsion-free and metric-compatible Levi-Civita connection, one can construct symmetric teleparallel gravity with generic affine connections of vanishing curvature and torsion, leaving the non-metricity tensor $Q_{\alpha\mu\nu}$ and its associated scalar $Q$ to govern gravitational dynamics \cite{adak}. Generalizing this setup leads to $f(Q)$ gravity, which showed tremendous success in recent years \cite{10,Pekar2020,exactfq,3,Ganesh:2025,yang1,ayuso,alwan}, despite some ongoing debate over the presence of ghost instabilities and strong-coupling problem and the possible remedies \cite{Gomes2024, Heisenberg2024, DAmbrosio2023, kun, Beltran2026}. A fundamental mathematical feature of symmetric teleparallel geometry is that the affine connection is mathematically independent of the spacetime metric. In most of its cosmological studies, a specific coordinate choice known as the coincident gauge is adopted, where the connection vanishes identically \cite{eric} reducing the covariant derivative to mere partial derivative. In contrast to Riemannian geometry-based gravity theory, the symmetric teleparallel formulation invite an additional temporal degree of freedom $\gamma(t)$ \cite{FLRW/connection,ad/bianchi,23}. This extra component alters the background field equations and significantly enriches the cosmological dynamics.  \\

Expanding this geometric landscape further, recent work has coupled scalar fields non-minimally to non-metricity, establishing the framework of scalar-non-metricity gravity \cite{41, 31}. This approach is driven by analogous developments in curvature-based scalar-tensor theories, such as Brans-Dicke and generalized quintessence models, as well as scalar-torsion theories in the metric teleparallel counterpart \cite{Faraoni:2004pi, Poplawski2020, Skugoreva2015, Basilakos2022, complex2022, androbrans}. Incorporating this scalar non-metricity coupling completes the ``geometric trinity of scalar-tensor gravity'', offering a richer theoretical formulation for modeling both early-Universe dynamics and late-time acceleration. The foundational work on scalar-non-metricity gravity was generalized into a broader five-parameter family incorporating mixed kinetic terms between the metric and scalar field, recovering both General Relativity and standard curvature-based scalar-tensor theories as specific limits \cite{runkla}. The scalar-non-metricity gravity naturally recovers $f(Q)$ gravity in the vanishing kinetic limit as well. Subsequent weak-field analyses using the Parametrized Post-Newtonian formalism demonstrated that generalized scalar-non-metricity theories with a massless scalar field are generically indistinguishable from General Relativity at the post-Newtonian level, allowing them to pass stringent Solar System bounds \cite{ppn}. To capture the most general ghost-free extensions with second-order field equations, the framework was further expanded into Symmetric Teleparallel Horndeski gravity \cite{bahahorn}. More recently, literature has shifted towards cosmological viability in theoretical and observational grounds \cite{85,53,74,54}, alongside ongoing efforts to constrain the theory's linear matter perturbations \cite{ganesh1} and analysis of its astrophysical solutions \cite{75}.\\

On the other hand, while the vast majority of cosmological studies assume a perfectly homogeneous and isotropic Friedmann-Lema\^itre-Robertson-Walker (FLRW) metric, testing the limits of spatial isotropy remains vital \cite{Amirhashchi2018,Amirhashchi2019}. Minor anisotropic signatures observed in the large-scale CMB map suggest that the early Universe may have possessed inherent directional expansion rates. A key result in theoretical cosmology demonstrates that specific Bianchi models, including the type $I$, serve as the homogeneous limit of linear cosmological perturbations in FLRW spacetime \cite{Pereira2019, Erickson2004}. Analyzing such anisotropy in the cosmological sector is of fundamental significance because it allows one to examine the isotropization mechanism, specifically, whether an initially anisotropic phase naturally evolves toward an isotropic FLRW state at late times under modified geometric dynamics. The simplest spatially homogeneous yet anisotropic metric is the Bianchi Type-I spacetime \cite{Akarsu20199,Russell20144} whose line element is given by
\begin{align}\label{ds:Bianchi}
ds^2=-dt^2+\sum^3_{l=1}a_l^2dx^ldx^l.
\end{align}
The directional scale factors $a_i$ produce the directional Hubble parameters $H_i=\dfrac{\dot a_i}{a_i}$. To obtain a compact and physically transparent set of cosmological equations, we reformulate the directional kinematics $(H_1, H_2, H_3)$ in terms of the mean Hubble parameter $H = \frac{1}{3}\sum_i H_i$ and the shear scalar $\sigma^2 = \sum_i (H_i - H)^2$. In this representation, $\sigma$ directly quantifies the departure from the isotropic flat FLRW limit ($\sigma \to 0$). While this reduction omits information regarding individual directional preferences and the triaxiality of the expansion, it captures the complete evolution of the volume expansion and total anisotropy, which are the primary observables governing cosmic isotropization and late-time dynamics \cite{51}. Extensive studies of modified gravity in a Bianchi type-I background have extracted key cosmological signatures, ranging from anisotropic shear evolution and isotropization mechanisms to dark energy dynamics and observational bounds on cosmic anisotropy, see \cite{barrow1997, adhav2012, sarmah2023, jaffe2005, jaffe2006, jaffe2006a, esposito2022, 18, 47, aluri, bianchiHubble} and references therein. \\

To systematically dissect the physical viability and asymptotic evolution of these complex cosmological models, the Dynamical Systems Approach (DSA) has emerged as an indispensable mathematical tool \cite{4, 38}. By casting non-linear differential field equations into an autonomous system of algebraic differential equations via Hubble-normalized dimensionless variables, DSA facilitates the identification of critical points representing distinct cosmological eras. This methodology has proven highly effective in mapping phase-space stability, verifying late-time attractors, and tracking the evolution from matter-dominated or shear-dominated regimes to stable de Sitter phases in various extended gravity theories \cite{33, 42, 55, 56, 57, 61, 62, 63, 83}.  \\

The present paper provides a comparative phase-space analysis of scalar non-metricity gravity in an anisotropic Bianchi-I background with two different types of compatible symmetric teleparallel connections, and the contrast between these two connection formulations is discussed. Our primary aim is to determine how shear anisotropy interacts with scalar non-metricity coupling and whether the extra degrees of freedom inherent in the second type of connections can resolve shear instabilities and successfully account for the evolution of the Universe. The subsequent sections will outline the geometrical foundations, formulate the autonomous dynamical systems for each connection class, and finally present a complete linear and non-hyperbolic stability analysis ending with a concluding section.


\section{The Fundamentals}

\subsection{Geometrical Foundations}

In the conventional Riemannian geometry of general relativity, the gravitational interaction is governed by the metric tensor $g_{\mu\nu}$ and its associated Levi-Civita connection, which is uniquely determined by the conditions of vanishing torsion and metric compatibility. By contrast, the curvature and torsion free symmetric teleparallel connection does not preserve the metric under parallel transport, establishing the non-metricity tensor as the fundamental geometric quantity through which gravitational interactions are formulated in this framework. Essentially, the non-metricity tensor measures the failure of metric-compatibility, defined as
\begin{equation}
Q_{\lambda\mu\nu} \equiv \nabla_{\lambda} g_{\mu\nu} = \partial_{\lambda} g_{\mu\nu} - {\Gamma^{\rho}}_{\lambda\mu} g_{\rho\nu} - {\Gamma^{\rho}}_{\lambda\nu} g_{\mu\rho},
\end{equation}
where $g_{\mu\nu}$ is the spacetime metric and ${\Gamma^{\rho}}_{\mu\nu}$ denotes the general affine connection, that can be decomposed in terms of the Levi-Civita connection $\mathring\Gamma$ and the disformation tensor $L$ as
\begin{equation}
{\Gamma^{\lambda}}_{\mu\nu} = {\mathring{\Gamma}^{\lambda}}_{\mu\nu} + {L^{\lambda}}_{\mu\nu},
\end{equation}
where
\begin{equation}
{L^{\lambda}}_{\mu\nu} = \frac{1}{2} g^{\lambda\rho} \left( -Q_{\mu\rho\nu} - Q_{\nu\rho\mu} + Q_{\rho\mu\nu} \right).
\end{equation}
The tensor known as the superpotential, or equivalently the non-metricity conjugate, is expressed as
\begin{equation} \label{P}
P^\lambda{}_{\mu\nu} = \tfrac{1}{4} \left( -2 L^\lambda{}_{\mu\nu} + Q^\lambda g_{\mu\nu} - \tilde{Q}^\lambda g_{\mu\nu} - \delta^\lambda{}_{(\mu} Q_{\nu)} \right),
\end{equation}
with two independent traces of the non-metricity tensor are introduced for convenience, as
\begin{equation}
Q_{\lambda} = {Q_{\lambda\mu}}^{\mu}, \qquad \overline{Q}_{\lambda} = {Q^{\mu}}_{\lambda\mu}.
\end{equation}
These quantities are used to construct the non-metricity scalar, which can be written compactly as
\begin{equation}
Q = Q_{\lambda\mu\nu} P^{\lambda\mu\nu},
\end{equation}
whose precise expression depends on the adopted index and sign conventions. This scalar provides the fundamental geometrical invariant in symmetric teleparallel gravity.

\subsection{Action and Field Equations}
The scalar--non-metricity theory in this work extends the symmetric teleparallel formulation by incorporating a scalar field $\phi$ into the gravitational action. The general form of the action was proposed and the field equations were derived in \cite{41}
\begin{equation}
S = \frac{1}{2\kappa} \int d^{4}x \sqrt{-g} \left[ f(\phi)Q - h_0(\phi) g^{\mu\nu} \nabla_{\mu}\phi \nabla_{\nu}\phi - U(\phi) + 2\kappa \mathcal{L}_{m} \right],
\end{equation}
where $\kappa$ denotes the gravitational coupling constant, $g$ is the determinant of the metric tensor, $f(\phi)$ represents the non-minimal coupling function, $h(\phi)$ determines the scalar field kinetic coupling function, $U(\phi)$ describes the scalar-field potential, and $\mathcal{L}_{m}$ denotes the Lagrangian density of matter. The functional forms of $f(\phi)$, $h(\phi)$, and $U(\phi)$ govern the specific cosmological behavior of the model. Varying the action with respect to the metric tensor yields the metric field equation 
\begin{equation}\label{eqn:FE1}
\kappa T_{\mu\nu} = f \mathring{G}_{\mu\nu} + 2 f' {P^{\lambda}}_{\mu\nu} \nabla_{\lambda}\phi - h_0 \nabla_{\mu}\phi \nabla_{\nu}\phi + \frac{1}{2} h_0 g_{\mu\nu} \nabla^{\alpha}\phi \nabla_{\alpha}\phi + \frac{1}{2} U g_{\mu\nu},
\end{equation}
where $T_{\mu\nu}$ is the matter energy-momentum tensor, $\mathring{G}_{\mu\nu}$ is the Einstein tensor constructed from the Levi-Civita connection, and primes denote differentiation with respect to $\phi$.

Variation of the action with respect to the scalar field $\phi$ yields the scalar field equation
\begin{equation}\label{eqn:FE2}
f' Q + h' \nabla^{\alpha}\phi \nabla_{\alpha}\phi + 2h_0 \mathring{\nabla}^{\alpha}\mathring{\nabla}_{\alpha}\phi - U' = 0.
\end{equation}
Furthermore, variation with respect to the affine connection provides an independent connection field equation considering a vanishing hypermomentum tensor

\begin{align}\label{eqn:FE3}
(\nabla_\mu-\tilde L_\mu)(\nabla_\nu-\tilde L_\nu)
(2fP^{\mu\nu }{}_\lambda)=0\,,
\end{align}
which can be expanded to
\begin{align}
2(\nabla_\lambda&-\tilde L_\lambda)(\nabla_\mu-\tilde L_\mu)
 (f P^{\lambda\mu}{}_\nu) 
 =\left(\m G^\lambda{}_\nu+\frac Q2\delta^\lambda{}_\nu\right) \nabla_\lambda f 
 +2\m\nabla_\mu\left(P^{\lambda\mu}{}_\nu\nabla_\lambda f\right)\,=0.
 \label{eqn:C1a}
\end{align}
In view of (\ref{eqn:FE2}), the divergence of  (\ref{eqn:FE1}) gives
\begin{align}\label{eqn:div1}
\kappa\m\nabla_\mu T^\mu{}_\nu
 =&\left(\m G^\lambda{}_\nu+\frac Q2\delta^\lambda{}_\nu\right) \nabla_\lambda f 
 +2\m\nabla_\mu\left(P^{\lambda\mu}{}_\nu\nabla_\lambda f\right)\,.
\end{align}
Hence we can conclude that the energy conservation is fulfilled in view of (\ref{eqn:FE3})--(\ref{eqn:div1}).

The metric field equations can alternatively be arranged into
\begin{equation}
f(\phi) \mathring{G}_{\mu\nu} = \kappa T_{\mu\nu}^{\mathrm{eff}},
\end{equation}
where $T_{\mu\nu}^{\mathrm{eff}}$ represents an effective energy-momentum tensor containing the ordinary matter contribution alongside the additional terms generated by the scalar field and its non-minimal coupling to non-metricity. These geometric and scalar contributions can be interpreted as an effective dark energy source in the gravitational equations, governing the acceleration or deceleration of the cosmological expansion.

Accordingly, scalar--non-metricity gravity provides a theoretical setting in which the cosmological dynamics depend on both the scalar-field evolution and the underlying affine geometry. The resulting field equations form the basis for constructing anisotropic cosmological models, identifying admissible solutions, and investigating their dynamical properties.


\subsection{The Cosmology in the Presence of Anisotropy}

Following the same methodology deployed in isotropic FLRW geometry \cite{FLRW/connection}, we investigate the following compatible symmetric teleparallel connections in the Bianchi I spacetime (only the nonvanishing terms are included):
\begin{align} \label{eqn:conn-BI}
\Gamma^t{}_{tt}=&C_1, 
	\quad  	\Gamma^t{}_{ii}=C_{2i}, 
	\quad		\Gamma^i{}_{it}=C_{3i}, 
\end{align}
where  $C_1$, $C_{2i}$ and $C_{3i}$ are temporal functions subject to the following criteria derived from the curvature-free constraints: 
\begin{align}
C_{2i}C_{3j}&=0; \quad (\text{for } i\neq j),\\
\dot C_{2i}+C_{2i}(C_1-C_{3i})&=0,\\
\dot C_{3i}-C_{3i}(C_1-C_{3i})&=0.
\end{align}
Defining 
\begin{align}
D_i=\dfrac{C_{2i}}{a_i^2}; \quad 
D=\dfrac13\sum^3_{l=1}D_l; \quad 
C_3=\dfrac13\sum^3_{l=1}C_{3l}.
\end{align}
The second constraint for the affine connection can be rewritten as 
\begin{align}\label{eq:Di}
\dot D_i+D_i(C_1-C_{3i}+2H_i)=0.
\end{align}
The corresponding Friedmann-like equations can be derived in a connection class-independent manner as
\begin{align}
\kappa p_i
=&\left(\dot H_i-3\dot H+3HH_i-6H^2-\frac {\sigma^2}2\right)f
    +\frac12\left(2H_i-6H+3C_3-2D_i+3D\right)\dot f
                -
    \frac12h_0\dot \phi^2    +\frac12U\,,\label{pi}\\    
\kappa\rho
=&\left(3H^2-\frac {\sigma^2}2\right)f
    +\frac12\left(3C_3-3D\right)\dot f
                    -
    \frac12h_0\dot \phi^2    -\frac12U\,,\\
0=&\partial_j\phi=\partial_j f
    ; \quad j=1,2,3\,.
\end{align}
We assume an isotropic pressure $p$, for which (\ref{pi}) yields
\begin{align}
    \kappa p
=&\left(-2\dot H-3H^2-\frac {\sigma^2}2\right)f
    +\frac12\left(-4H+3C_3+D\right)\dot f
                 -
    \frac12h_0\dot \phi^2    +\frac12U;  \quad    \sum^3_{l=1}p_i=3p\,,
\end{align}
where the dot notation $(.)$ represents differentiation with respect to the e-folding number which is $N$, defined as $N=\ln a$, where $d/dN$ denotes the derivative with respect to $N$.

The non-metricity scalar 
is 
\begin{align}
Q=&3\{\dot C_3+\dot D+3H(C_3+D)\}-6H^2+\sigma^2.
\end{align}
Moreover, the modified continuity relation reduces to

\begin{align}
\kappa\dot\rho+\kappa\sum^3_{l=1}H_l(\rho+p_l)
=&-\left(\dfrac{6\dot D+9HD-9HC_3}2+\sum^3_{l=1}H_lD_l\right)\dot f
    +\frac{3C_3-3D}2\ddot f  \,.
\end{align}

In our present study, we consider the potential given by $U(\phi) = U_0 e^{a{\phi}}$ and a power law form of the coupling function $f(\phi) = b \phi^m$.

The anisotropy evolution equation is given by 
\begin{equation}
\dot{\sigma} = -\,\sigma\left(\frac{\dot{f}}{f}+ 3H \right ).
\label{sigmadot}
\end{equation}
In the following section, a phase space analysis on two different connections will be conducted.


\section{Phase space Analysis}

\subsection{Connection Class I}
In this formulation, we take $C_1=\gamma$ and $C_{2i}=C_{3i}=0$ for $i=1,2,3$, and thus 
\begin{align}
Q=&-6H^2+\sigma^2.
\end{align}
The Friedmann-like equations reduce to
\begin{align}
\kappa p
 \label{eqn:27}
=&\left(-2\dot H-3H^2-\frac {\sigma^2}2\right)f
    -2H\dot f
    -\frac12h_0\dot \phi^2    +\frac12U;  \quad 
     \sum^3_{l=1}p_i=3p\,,\\
\kappa\rho 
 \label{eqn:28}
=&\left(3H^2-\frac {\sigma^2}2\right)f
     -\frac12h_0\dot \phi^2    -\frac12U  .
\end{align}
The scalar field equation becomes
\begin{equation} \label{eqn:30}
2h_0\ddot{\phi} + 6h_0H\dot{\phi} - f^{\prime}(\sigma^2 - 6H^2) + U^{\prime} = 0  .
\end{equation}
The modified continuity relation can then be derived 

\begin{equation} \label{eqn:31}
\kappa \dot\rho
+\kappa\sum_{i=1}^{3}H_i(\rho+p_i)
=0.
\end{equation}
From Eq (\ref{eqn:28}), we have
\begin{equation}
\frac{\kappa\rho}{3fH^2}
=
1-\frac{\sigma^{2}}{6H^{2}}
-\frac{h_0\dot\phi^2}{6fH^2}
-\frac{U}{6fH^2}.
\end{equation}
In the present analysis, we consider the pressureless dust-dominated era. 
We introduce dimensionless dependent variables through the $H$-normalization framework.
\begin{equation}
x^2=\frac{\dot{\phi}^{2}}{6fH^{2}},\;
y=\frac{U}{3fH^{2}},\;
s=\frac{\kappa\rho}{3fH^{2}},\;
\Sigma=\frac{\sigma^{2}}{6H^{2}},\;
\lambda=\frac{U'\sqrt{f}}{U},\;
\zeta=\frac{f'}{\sqrt{f}},\;
\Gamma=\frac{U''U}{U'^2},\;
\Delta=\frac{f''f}{f'^2}.
\end{equation}
The constraint equation becomes
\begin{equation} \label{eqn:34}
{
s=1-\Sigma-h_0x^2-\frac{y}{2}
}.
\end{equation}
By setting $p = 0$ in Eq (\ref{eqn:27}), the field equation takes the form,
\begin{equation}
{\frac{\dot H}{H^2}
=
-\frac32
-\frac32\Sigma
-\sqrt6\,x\zeta
-\frac32 h_0x^2
+\frac34 y} .
\end{equation}
It is worth noting that the variables $x$ and $y$ are not bounded and may assume any real value, including values that approach infinity. Therefore, to investigate the dynamical behaviour of the system in the asymptotic regime, we introduce a set of compactified variables for a more comprehensive analysis.

\subsubsection{Finite Critical Point Analysis}

By making use of (\ref{sigmadot}), (\ref{eqn:27}), and (\ref{eqn:30}), the general form of the dynamical system can be expressed as follows

\begin{equation}
\overline{x}=
\frac{\left(
6h_0^{2}x^{3}
+2\sqrt{6}\,h_0\,x^{2}\,\zeta
+\sqrt{6}\left(-\lambda y+2\zeta(-1+\Sigma)\right)
-3h_0\,x\left(2+y-2\Sigma\right)
\right)}{4h_0}  ,
\end{equation} 

\begin{align}
\overline{y}=
\frac{y\left(
6
+6h_0\,x^{2}
-3y
+2\sqrt{6}\,x\bigl(\lambda+\zeta\bigr)
+6\Sigma
\right)}{2}\  ,
\end{align}


\begin{align}
\overline\Sigma=
\frac{3}{2}\,
\Sigma
\left(
-2
+2h_0\,x^{2}
-y
+2\Sigma
\right)  ,
\end{align}

\begin{align}
\overline\lambda=
\sqrt{\frac{3}{2}}\,
\lambda\,x
\left(
2\lambda\left(-1+\Gamma\right)
+\zeta
\right)  ,
\end{align}

\begin{align}
\overline\zeta=
\sqrt{\frac{3}{2}}\,
x
\left(
-1+2\Delta
\right)
\zeta^{2}  ,
\end{align}
The equation of state (EoS) parameter for the total fluid, i.e. $w_{\mathrm{eff}}=-1-\frac{2}{3}\frac{\dot{H}}{H^{2}}$, is given as
\begin{equation}
w_{\text{eff}} = \Sigma + \frac{2\sqrt{6}}{3}x\zeta + h_0x^2 - \frac{1}{2}y .
\end{equation}
The deceleration parameter, i.e. $q=-1-\frac{\dot{H}}{H^{2}}$, is given as
\begin{equation}
q = \frac{1}{2} + \frac{3}{2}\Sigma + \sqrt{6}x\zeta + \frac{3}{2}h_0x^2 - \frac{3}{4}y .
\end{equation}
Based on our power-law non-minimal coupling and exponential scalar potential functions, the dimensionless parameters \(\Gamma\) and \(\Delta\) are respectively determined to be

\begin{equation}\label{eqn:Rho&Delta}
\Gamma = 1 ,
\qquad
\Delta=1-\frac{1}{m}  .
\end{equation} 
By imposing these assumptions, the autonomous system can be expressed as


\begin{equation} \label{eqn:x1}
\overline{x}=
\frac{\left(
6h_0^{2}x^{3}
+2\sqrt{6}\,h_0\,x^{2}\,\zeta
+\sqrt{6}\left(-\lambda y+2\zeta(-1+\Sigma)\right)
-3h_0\,x\left(2+y-2\Sigma\right)
\right)}{4h_0}  ,
\end{equation}

\begin{align}
\overline{y}=
\frac{y\left(
6
+6h_0\,x^{2}
-3y
+2\sqrt{6}\,x\bigl(\lambda+\zeta\bigr)
+6\Sigma
\right)}{2}\  ,
\end{align}

\begin{align}
\overline\lambda=
\sqrt{\frac{3}{2}} 
\lambda x 
\zeta  ,
\end{align}

\begin{align}
\overline\zeta=
\sqrt{\frac{3}{2}} x 
\left(\frac{m-2}{m}\right) 
\zeta^2  ,
\end{align}

\begin{align} \label{eqn:Sigma1}
\overline\Sigma=
\frac{3}{2}\,
\Sigma
\left(
-2
+2h_0\,x^{2}
-y
+2\Sigma
\right)  .
\end{align}

\begin{table*}[htbp]
\centering
\begin{tabular}{|c|c|c|c|c|}
\hline
\textbf{Critical point}
& $(x,y,\lambda,\zeta,\Sigma)$
& \textbf{Existence}
& $w_{\mathrm{eff}}$
& $q$ \\
\hline

$P_1$
& $(0,0,\lambda,\zeta,1)$
& $\lambda,\zeta$ arbitrary
& $1$
& $2$ \\
\hline

$P_2$
& $(x,0,0,\zeta,1-h_0x^2)$
& $x,\zeta$ arbitrary
& $1 + \frac{2\sqrt{6}}{3}x\zeta$
& $2 + \sqrt{6}x\zeta$ \\
\hline

$P_3$
& $(0,0,0,\zeta,0)$
& $\zeta$ arbitrary
& $0$
& $\frac{1}{2}$ \\
\hline




$P_{4\pm}$
& $\left(\pm\dfrac{1}{\sqrt{h_0}},0,0,\zeta,0\right)$
& $h_0>0$
& $1 \pm \frac{2\sqrt{6}}{3\sqrt{h_0}}\zeta$
& $2 \pm \frac{\sqrt{6}}{\sqrt{h_0}}\zeta$ \\
\hline


$P_5$
& $\left(x,0,0,-\dfrac{\sqrt{6}}{x},1-h_0x^2\right)$
& $x\neq 0$
& $-3$
& $-4$ \\
\hline

$P_6$
& $(0,2,0,0,0)$
& Always
& $-1$
& $-1$ \\
\hline

\end{tabular}%
\caption{Critical points and their physical properties.}
\label{tab:critical_points I}
\end{table*}

\begin{table}[htbp]
\centering
\small
\begin{tabular}{|c|c|c|}
\hline
\textbf{Point} & \textbf{Eigenvalues } & \textbf{Stability} \\ \hline
$P_1$ & $\left\{0,0,0,3,6\right\}$ & unstable \\ \hline
$P_2$ & $\left\{0,0,0,3,6+\sqrt{6}x\zeta\right\}$ &  unstable, non-hyperbolic \\ \hline
$P_3$ & $\left\{0,0,-3,-\frac{3}{2},3\right\}$ & saddle, non-hyperbolic \\ \hline
$P_{4\pm}$ & $\left\{0,0,0,3,\frac{6\sqrt{h_0}\pm\sqrt{6}\zeta}{\sqrt{h_0}}\right\}$ & unstable, non-hyperbolic  \\ \hline
$P_5$ & $\left\{0,0,0,0,3\right\}$ & unstable \\ 
\hline
$P_6$ & $\left\{0,0,-6,-3,-3\right\}$ & non-hyperbolic \\ 
\hline
\end{tabular}
\caption{Eigenvalues and Stability.}
\label{tab:eigenvalues_stability I}
\end{table}
The properties of the critical points (CPs) corresponding to the dynamical system (\ref{eqn:x1})-(\ref{eqn:Sigma1}) are summarized in Table \ref{tab:critical_points I} and \ref{tab:eigenvalues_stability I}, including their existence condition,  $w_{\mathrm{eff}}$ , $q$ , eigenvalues and stability analysis. In particular, the critical points \(P_1\), \(P_2\), and \(P_5\) admit anisotropic cosmological solutions, as indicated by their non-zero normalized shear variable \(\Sigma\) in Table \ref{tab:critical_points I}. \\

The critical points of the system within the framework of Connection Class I provide insight into the
possible cosmological evolution of the anisotropic scalar--non--metricity
model. Their physical properties are characterized by the effective
equation-of-state parameter, $w_{\mathrm{eff}}$, and the deceleration
parameter, $q$. The local stability of each critical point is
investigated by evaluating the eigenvalues of the corresponding
Jacobian matrix. In this formulation, the normalized shear variable
$\Sigma$ allows the anisotropic behaviour of the cosmological
solutions to be examined alongside the scalar-field dynamics. \\

The critical point \(P_1\) represents an anisotropic, shear-dominated cosmological regime, characterized by a non-zero normalized shear variable \(\Sigma=1\), with \(w_{\mathrm{eff}}=1\) and \(q=2\). These values describe a stiff-like effective equation of state and decelerated expansion, which refers to the early phase of the Universe.
Its eigenvalue spectrum contains positive eigenvalues, indicating
that the point is unstable. Therefore, $P_1$ does not represent a
stable late-time cosmological solution. Since the normalized shear variable is given by \(\Sigma=1-h_0x^2\), this critical point represents an anisotropic solution whenever \(\Sigma\neq 0\), whereas the isotropic limit is recovered when \(\Sigma=0\).

The critical point $P_2$ represents a family of solutions whose
effective equation-of-state and deceleration parameters depend on
the phase-space coordinates $x$ and $\zeta$. In particular,
\[
w_{\mathrm{eff}}(P_2)=1 + \frac{2\sqrt{6}}{3}x\zeta,
\qquad
q(P_2)=2+\sqrt{6}\,x\zeta.
\]
Consequently, the effective cosmological behaviour depends on the
interaction between these variables. By taking any of these variables to vanish, the physical behavior would be the same as at the critical point $P_1$. The positive eigenvalue
associated with this point indicates an unstable direction.

The critical point $P_3$ corresponds to dust-like effective
expansion, with $w_{\mathrm{eff}}=0$ and $q=1/2$. This behaviour
is consistent with a decelerating cosmological epoch. However,
the eigenvalues include both positive and negative values, together
with zero eigenvalues. Thus, $P_3$ is classified as a non-hyperbolic
saddle point. It describes a transient matter-like stage in the
cosmological evolution.

The critical points $P_4$ correspond to two scalar-kinetic
branches, distinguished by the opposite signs of the variable $x$.
Their effective equation-of-state and deceleration parameters are
given by
\[
w_{\mathrm{eff}}(P_4)
=1\pm\frac{2\sqrt{6}}{3\sqrt{h_0}}\,\zeta,
\qquad
q(P_4)=2\pm\frac{\sqrt{6}}{\sqrt{h_0}}\,\zeta,
\]
where $h_0>0$. These expressions show that the effective
cosmological behaviour depends on the parameter $\zeta$. Again, for a vanishing value of $\zeta$, these points correspond to the stiff-fluid decelerated Universe.
Both points possess positive eigenvalues and zero eigenvalues,
indicating instability behavior, respectively.
Therefore, these points can be identified as a stable
late-time attractor.

The critical point \(P_5\) represents an anisotropic cosmological solution characterized by a non-zero normalized shear variable \(\Sigma=1-h_0x^2\). It is characterized by \(w_{\mathrm{eff}}=-3\) and \(q=-4\), corresponding to a phantom-like effective expansion. However, the eigenvalue spectrum contains a positive eigenvalue, indicating that the point is unstable. This illustrates that accelerated expansion alone is insufficient to establish the viability of a critical point as a late-time cosmological attractor.

\begin{figure}[t]
	\includegraphics[scale=0.38]{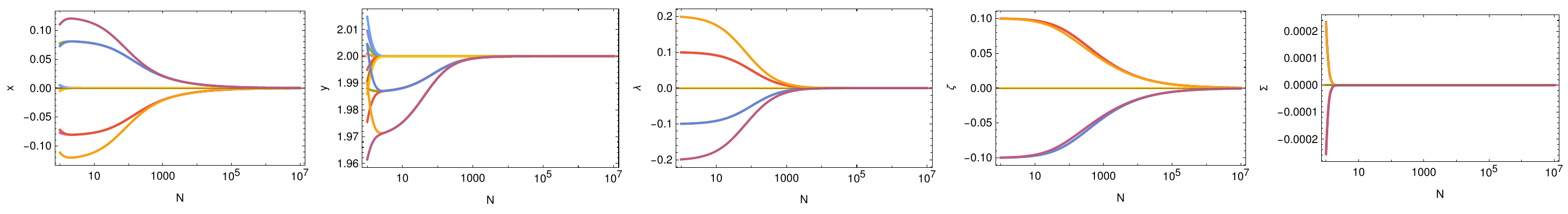}
	\caption{Projection of perturbations along $x ,y, \lambda,\zeta,\Sigma$ for critical point $P_6$ for $h_0=1, m=3$.}
	\label{P6stability}
\end{figure}

\begin{figure}[htbp]
    \centering

    \begin{subfigure}{0.32\linewidth}
        \centering
        \includegraphics[width=\linewidth]{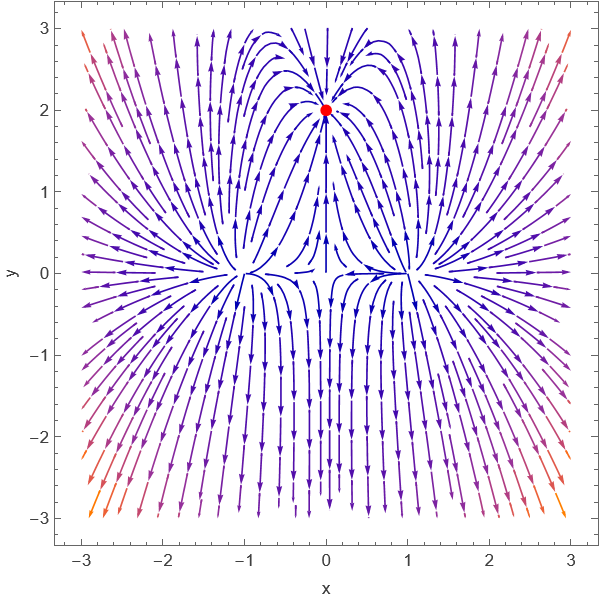}
        \caption{Phase-space portrait of the critical point $P_6$ for $x$ against $y$.}
        \label{fig:plot_xy}
    \end{subfigure}
    \hfill
    \begin{subfigure}{0.32\linewidth}
        \centering
        \includegraphics[width=\linewidth]{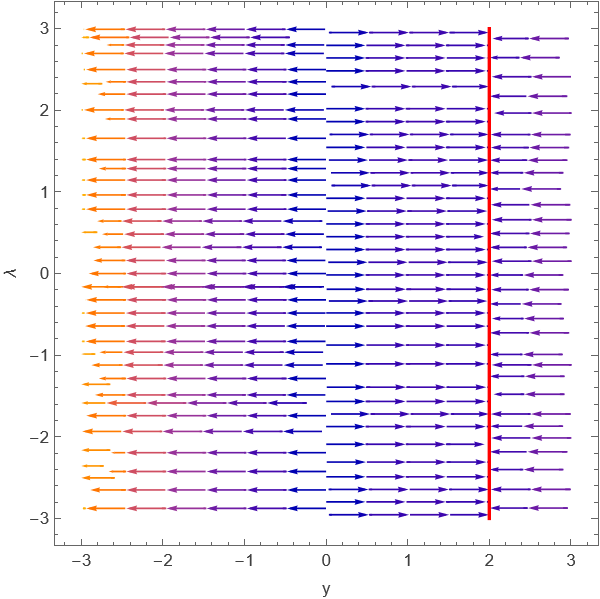}
        \caption{Phase-space portrait of the critical point $P_6$ for $y$ against $\lambda$.}
        \label{fig:plot_ylambda}
    \end{subfigure}
    \hfill
    \begin{subfigure}{0.32\linewidth}
        \centering
        \includegraphics[width=\linewidth]{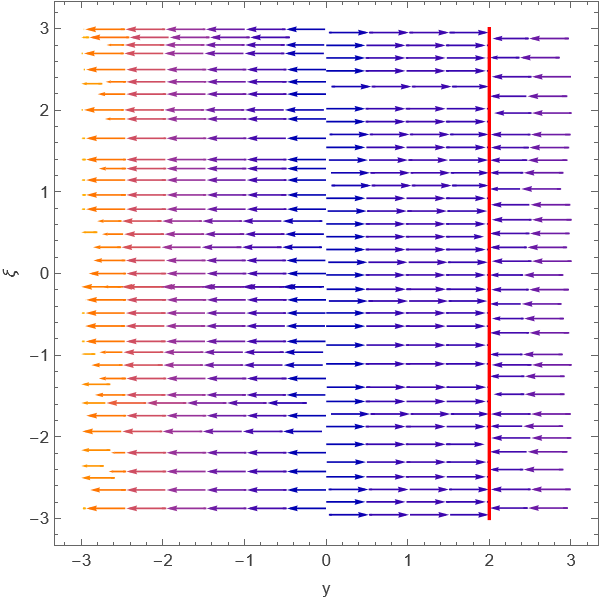}
        \caption{Phase-space portrait of the critical point $P_6$ for $y$ against $\zeta$.}
        \label{fig:plot_yzeta}
    \end{subfigure}
    
\caption{Phase-space portraits of critical point $P_6$, for $h_0=1$.}
\label{P6 plots}

\end{figure}

\begin{figure}[htbp]
    \centering
    \captionsetup{width=\linewidth}
    \includegraphics[width=0.5\linewidth]{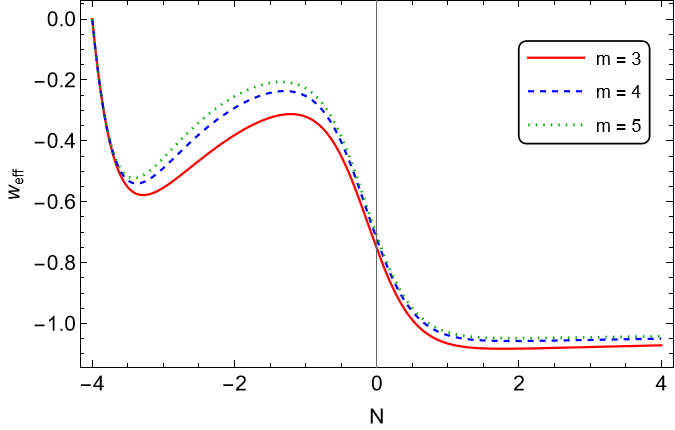}
    \caption{Evolution of the equation of state parameter $w_{\text{eff}}$ of the dynamical system (\ref{eqn:x1})-(\ref{eqn:Sigma1}) for different values of $m$, with initial conditions ($x[0]=10^{-20}, y[0]=2.3\times 10^{-5}, \lambda[0]=10^{-2}, \zeta[0]=1.1, \Sigma[0]=10^{-5}$) for $h_0=1$.}
    \label{fig:Weff1 plot}
\end{figure}

Finally, the critical point $P_6$ satisfies
\[
w_{\mathrm{eff}}=-1,
\qquad
q=-1,
\]
and therefore corresponds to a de Sitter solution. This point is
of particular interest because de Sitter expansion provides a
possible description of the late-time accelerated Universe.
Nevertheless, the eigenvalue spectrum contains zero eigenvalues.
Consequently, $P_6$ is non-hyperbolic, and its complete stability
cannot be established using linear analysis alone. To determine the stability properties of $P_6$ in the non-hyperbolic case, we employ a numerical perturbation analysis, a method that has been widely used in the literature to investigate the stability behavior of non-hyperbolic critical points \cite{83,Dutta2019}. Specifically, we perturb the system in all phase-space directions around the critical point and numerically integrate the autonomous system to study the asymptotic evolution of the trajectories as $N\rightarrow\infty$. If the perturbed trajectories converge back to the critical point, the point is regarded as stable; otherwise, it is unstable. The corresponding numerical results are displayed in Fig.~\ref{P6stability}. From Fig.~\ref{P6stability}, it is evident that trajectories originating in the vicinity of $P_6$ approach the critical point as $N\rightarrow\infty$ indicating that $P_6$ acts as an attractor of the dynamical system. We therefore conclude that the critical point $P_6$ is a stable point. We also use a qualitative approach, i.e., plotting the 2D phase portrait along different axes to further confirm the stability behavior of the analysis for
this critical point. The phase portrait trajectories converge toward this point, as shown in Fig.~\ref{P6 plots}, indicating its stable behavior. Moreover, we present the qualitative evolution of the equation of state parameter $w_{\rm eff}$ in Fig.~\ref{fig:Weff1 plot}.

Overall, the system within the framework of Connection Class I admits critical points describing
shear-dominated, dust-like, scalar-kinetic, phantom-like, and
de Sitter effective cosmological regimes. However, the eigenvalue
analysis identifies unstable or non-hyperbolic behavior among
the listed points. In particular, the isotropic de Sitter point $P_6$ remains
a stable late-time attractor solution.

\subsubsection{Analysis at infinity}
As discussed previously, the variables are not bounded. Therefore, to investigate the asymptotic behavior of the dynamical system (\ref{eqn:x1})–(\ref{eqn:Sigma1}), we employ the Poincaré compactification technique by introducing the corresponding compactified variables as follows:
\begin{equation}
x = \frac{X}{\rho}, \qquad
y = \frac{Y}{\rho}, \qquad
\Sigma = \frac{K}{\rho} .
\end{equation}
where $\rho = \sqrt{1-X^2-Y^2-{K}^2}$.
 We define the new independent variable $dt = \sqrt{1-X^2-Y^2-{K}^2}dT$, where $ X^2 \leq 1$,
$Y^2 \leq 1$, and ${K}^2 \leq 1$
with the constraint $1-X^2-Y^2-{K}^2 \geq 0$. This framework is particularly important for characterizing the critical points at infinity and determining whether Big Rip or Big Crunch singularities can emerge as asymptotic attractors. The presence of such singular behavior may have significant implications for the physical viability and consistency of the theory. 
\vspace{0.1cm}

At infinity, the dynamical system (\ref{eqn:x1})–(\ref{eqn:Sigma1}) becomes

\begin{align}
\frac{dX}{dT}
&= L_1\left(X,Y,K,\lambda,\zeta;m,h_0\right)  , 
\end{align} 

\begin{align}
\frac{dY}{dT}
&= L_2\left(X,Y,K,\lambda,\zeta;m,h_0\right)  ,
\end{align}

\begin{align}
\frac{d\lambda}{dT}
&= L_3\left(X,Y,K,\lambda,\zeta;m,h_0\right)  ,
\end{align}

\begin{align}
\frac{d\zeta}{dT}
&= L_4\left(X,Y,K,\lambda,\zeta;m,h_0\right)  ,
\end{align}

\begin{align}
\frac{d{K}}{dT}
&= L_5\left(X,Y,K,\lambda,\zeta;m,h_0\right)  .
\end{align}

The equation of state (EoS) and deceleration parameters in terms of these new variables are given as
\begin{equation}
w_{\rm eff} = \frac{6K\rho + 4\sqrt{6}X\zeta\rho + 6h_0 X^2 - 3Y\rho}{6\rho^2},
\end{equation}

\begin{equation}
q = \frac{2\rho^2 + 6K\rho + 4\sqrt{6}X\zeta\rho + 6h_0 X^2 - 3Y\rho}{4\rho^2}.
\end{equation}

\begin{table}[h!]
\centering
\begin{tabular}{|c|c|c|c|c|c|}
\hline
Critical point & $(X, Y, \lambda, \zeta, K)$ & Existence & $w_{\rm eff}$ & $q$ & Stability \\ \hline
$A_{1\pm}$ & $(0, Y, \lambda, \zeta, \pm \sqrt{1 - Y^2})$ & $Y^2 \le 1$ & $\pm\infty$ & $\pm\infty$ & unstable \\ \hline
$A_{2\pm}$ & $(X, Y, 0, \zeta, \pm \sqrt{1 - X^2 - Y^2})$ & $X^2 + Y^2 \le 1$ & $\pm\infty$ & $\pm\infty$ & unstable \\ \hline
$A_{3\pm}$ & $(0, \pm1, \lambda, \zeta, 0)$ & Always & $\pm\infty$ & $\pm\infty$ & unstable \\ \hline
$A_{4}$ & $(0, 0, \lambda, \zeta, 1)$ & Always & $\infty$ & $\infty$ & unstable \\ \hline
$A_{5}$ & $(0, Y, 0, \zeta, Y/2)$ & Always & $0$ & $\frac{1}{2}$ & unstable \\ \hline
$A_{6\pm}$ & $(0, Y, 0, \zeta, \pm \sqrt{1 - Y^2})$ & $Y^2 \le 1$ & $\pm\infty$ & $\pm\infty$ & unstable \\ \hline
$A_{7}$ & $(X, 0, 0, \zeta, 0)$ & Always & $\infty$ & $\infty$ & unstable \\ \hline
$A_{8}$ & $(X, Y, 0, 0, Y/2)$ & Always & $\infty$ & $\infty$ & unstable \\ \hline
$A_{9\pm}$ & $(0, \pm1, 0, \zeta, 0)$ & Always & $\pm\infty$ & $\pm\infty$ & unstable \\ \hline
$A_{10}$ & $(0, 0, 0, \zeta, 1)$ & Always & $\infty$ & $\infty$ & unstable \\ \hline
$A_{11}$ & $(0, 0, 0, \zeta, 0)$ & Always & $0$ & $\frac{1}{2}$ & unstable \\ \hline
$A_{12}$ & $(0, 0, 0, 0, 0)$ & Always & $\infty$ & $\infty$ & unstable \\ \hline
$A_{13}$ & $\left(X, -\sqrt{1-X^2}, 0, \frac{-6\sqrt{1-X^2} + 3h_0^2\sqrt{1-X^2}}{4\sqrt{6}X}, 0\right)$ & $X \ne 0, X^2 \le 1$ & $\infty$ & $\infty$ & unstable \\ \hline
$A_{14}$ & $\left(X, \sqrt{1-X^2}, 0, \frac{2\sqrt{6}\sqrt{1-X^2} - \sqrt{6}h_0^2\sqrt{1-X^2}}{8X}, 0\right)$ & $X \ne 0, X^2 \le 1$ & $\infty$ & $\infty$ & unstable \\ \hline
\end{tabular}
\caption{Critical points and their physical properties.}
\label{AI I:critical_points}
\end{table}

The existence and physical characteristics of the critical points at infinity are summarized in Table \ref{AI I:critical_points}. The analysis indicates that the critical points $A_{1\pm}$, $A_{2\pm}$, $A_{3\pm}$, $A_{4}$, $A_{6\pm}$, $A_{7}$, $A_{8}$, $A_{9\pm}$, $A_{10}$, $A_{12}$, $A_{13}$ and $A_{14}$  are associated with cosmological scenarios characterized by $w_{\rm eff} = \pm\infty$ and $q = \pm\infty$, corresponding to either a Big Crunch or a Big Rip singularity.  In contrast, the points $A_{5}$ and $A_{11}$ represent a decelerated Universe dominated by dust-like matter, with
$w_{\rm eff} = 0$ and deceleration parameter $q = \frac{1}{2}$. Although a detailed stability analysis is not presented, these critical points exhibit saddle-like behavior whenever they exist.


\footnotetext{The symbolic notations $L_1,L_2,L_3,L_4,L_5$ are used; the complete dynamical system equations at infinity are provided in Appendix \ref{Appendix A}}


\subsection{Formulation: Connection Class II}

In this formulation, we take 
$C_{2i}=0$ and $C_{3i}=\gamma_i$, which is a temporal function for $i=1,2,3$. Additionally, assume not all $\gamma_i=0$. 
Then $C_1$ can be obtained from the relation: $\dot\gamma_i=\gamma_i(C_1-\gamma_i)$. With 
$\gamma=\dfrac13\sum^3_{l=1}\gamma_l$, the non-metricity scalar becomes
\begin{align}
Q=&3\{\dot \gamma+3H\gamma\}-6H^2+\sigma^2.
\end{align}
The Friedmann-like equations reduce to
\begin{align}
\kappa p
\label{eqn:Kp2}
=&\left(-2\dot H-3H^2-\frac {\sigma^2}2\right)f
    +\frac12\left(-4H+3\gamma\right)\dot f
    -\frac12h_0\dot \phi^2    +\frac12U;  \quad 
     \sum^3_{l=1}p_i=3p\,,\\    
\kappa\rho
\label{eqn:Krho2}
=&\left(3H^2-\frac {\sigma^2}2\right)f
    +\frac{3\gamma}2\dot f
     -\frac12h_0\dot \phi^2    -\frac12U\,.
\end{align}
The scalar field equations reduce to
\begin{align}\label{eqn:SFE2}
2h_0\ddot{\phi} + 6h_0H\dot{\phi} - f'(\sigma^2 - 6H^2 + 9H\gamma + 3\dot{\gamma}) + U' &= 0  .
\end{align}
The connection field equation is given by 

\begin{align}\label{connfe}
    \dfrac{9H\gamma}2\dot f
    +\frac{3\gamma}2\ddot f =0  .
\end{align}
The modified continuity relation can then be derived as
\begin{align}
\kappa\dot\rho+\kappa\sum^3_{l=1}H_l(\rho+p_l)
=&\dfrac{9H\gamma}2\dot f
    +\frac{3\gamma}2\ddot f=0.
\end{align}

We observe that the additional degree of freedom influences the dynamical system solely through terms containing derivatives of the coupling function $f(\phi)$. Hence, this degree of freedom becomes dynamically relevant only when a non-minimal coupling is present.
We can write the Eq (\ref{eqn:Krho2}) as
\begin{equation}
\frac{\kappa\rho}{3fH^{2}}
=
1
-\frac{\sigma^{2}}{6H^{2}}
+\frac{\gamma\dot{\phi} f'}{2fH^{2}}
-\frac{h_0\dot{\phi}^{2}}{6fH^{2}}
-\frac{U}{6fH^{2}}  .
\end{equation} 
Defining of dimensionless variables within the $H$-normalization framework
\begin{equation}
x^2=\frac{\dot{\phi}^{2}}{6fH^{2}},\;
y=\frac{U}{3fH^{2}},\;
z=\frac{\gamma}{H},\;
s=\frac{\kappa\rho}{3fH^{2}},\;
\Sigma=\frac{\sigma^{2}}{6H^{2}},\;
\lambda=\frac{U'\sqrt{f}}{U},\;
\zeta=\frac{f'}{\sqrt{f}},\;
\Gamma=\frac{U''U}{U'^2},\;
\Delta=\frac{f''f}{f'^2}  .
\end{equation}
The constraint equation is
\begin{equation}\label{eqn:CE2}
s = 1 - \Sigma +\sqrt{\frac{3}{2}}z\zeta x- h_0x^2 - \frac{y}{2}  .
\end{equation}
From Eq (\ref{eqn:Kp2}) by considering $p = 0$, we can get following
\begin{equation}\label{eqn:p=0}
\frac{\dot{H}}{H^2} = -\frac{3}{2} - \frac{3}{2}\Sigma +\frac{3xz}{2} - \sqrt{6}x\zeta - \frac{3}{2}h_0x^2 + \frac{3}{4}y  .
\end{equation}
Likewise, the variables $x$, $y$, and $z$ are unbounded and can assume values throughout the real domain. Consequently, their dynamical trajectories may extend towards infinity. To examine the asymptotic behavior of the system, we introduce compactified variables, enabling a more complete investigation of the dynamical evolution, particularly in the regime at infinity.

\subsubsection{Finite Critical Point Analysis}
The general dynamical system equations by utilizing the relations (\ref{sigmadot}), (\ref{eqn:SFE2}), (\ref{connfe}) and (\ref{eqn:p=0}) can be formulated as,

\begin{align}
\overline{x} = \frac{1}{4} x \left[ 6 h_0 x^2 + \sqrt{6} x \left( 2 - 3 z - 4 \Delta\right) \zeta - 3 (2 + y - 2 \Sigma) \right]  ,
\end{align} 

\begin{align}
\overline{y} = \frac{1}{2} y \left[ 6 + 6 h_0 x^2 - 3 y + \sqrt{6} x \left( 2 \lambda +  \zeta(2 - 3 z) \right) + 6 \Sigma \right]  ,
\end{align} 

\begin{align}
\overline\lambda = \sqrt{\frac{3}{2}} \lambda x \left[ 2 \lambda \left( \Gamma - 1 \right) + \zeta \right]  ,
\end{align} 

\begin{align}
\overline\zeta = \sqrt{\frac{3}{2}} x \left( 2 \Delta - 1 \right) \zeta^2  ,
\end{align} 

\begin{align}
\overline\Sigma = -\frac{3}{2}\Sigma \left( 2 - 2 h_0 x^2 + y + \sqrt{6} x z \zeta - 2 \Sigma \right)  ,
\end{align} 

\begin{align}
\overline{z} = \frac{y \left( 4 \lambda - 3 z \zeta \right) + \zeta \left[ 2 h x^2 \left( 3 z - 8 \Delta \right) + \sqrt{6} x (4 - 3 z) z \zeta + 2 (3 z - 4) (\Sigma - 1) \right]}{4 \zeta}  .
\end{align} 

The EoS $w_{\rm eff}$ and deceleration parameter $q$ are expressed as
\begin{align}
    w_{\rm eff} &= \Sigma - xz + \frac{2\sqrt{6}}{3}x\zeta + h_0 x^2 - \frac{1}{2}y, \\[10pt]
    q &= \frac{1}{2} + \frac{3}{2}\Sigma - \frac{3}{2}xz + \sqrt{6}x\zeta + \frac{3}{2}h_0 x^2 - \frac{3}{4}y.
\end{align}

Now, using (\ref{eqn:Rho&Delta}), we can rewrite the autonomous system as,

\begin{align} \label{eqn:x2}
\overline{x} = \frac{1}{4} x \left[ 6 h_0 x^2 + \sqrt{6} x \left( \frac{4}{m} - 3z - 2 \right) \zeta - 3 (2 + y - 2\Sigma) \right]  ,
\end{align} 

\begin{align}
\overline{y}=
\frac{1}{2} y \left( 6 + 6 h_0 x^2 - 3 y + \sqrt{6} x  \left( 2 \lambda + \zeta(2 - 3 z)  \right) + 6 \Sigma \right)  ,
\end{align}

\begin{align}
\overline{z} = \frac{y (4\lambda - 3z\zeta) + \zeta \left[ 2 h_0 x^2 \left( 3z - 8 + \frac{8}{m} \right) + \sqrt{6} x (4 - 3z) z \zeta + 2 (3z - 4)(\Sigma - 1) \right]}{4\zeta},
\end{align} 

\begin{align}
\overline\lambda=
\sqrt{\frac{3}{2}} 
\lambda x 
\zeta  ,
\end{align}

\begin{align}
\overline\zeta=
\sqrt{\frac{3}{2}} x 
\left(\frac{m-2}{m}\right) 
\zeta^2  ,
\end{align}

\begin{align} \label{eqn:Sigma2}
\overline\Sigma=
-\frac{3}{2}\Sigma \left( 2 - 2 h_0 x^2 + y + \sqrt{6} x z\zeta - 2 \Sigma \right)  . 
\end{align}

\begin{table}[htbp]
\centering
\renewcommand{\arraystretch}{1.8}
\begin{tabular}{|c|c|c|c|c|}
\hline
\textbf{Critical point} & $(x, y, z, \lambda, \zeta, \Sigma)$ & \textbf{Existence} & $w_{\rm eff}$ & $q$ \\ \hline
$P_1$ & $(0, 0, z, \lambda, \zeta, 1)$ & $z, \lambda, \zeta = \text{arbitrary}$ & $1$ & $2$ \\ \hline
$P_2$ & $\left(0, 2, z, \frac{1}{2}(3z-2)\zeta, \zeta, 0\right)$ & $z, \zeta = \text{arbitrary}$ & $-1$ & $-1$ \\ \hline
$P_3$ & $\left(0, 0, \frac{4}{3}, \lambda, \zeta, 0\right)$ & $\lambda, \zeta = \text{arbitrary}$ & $0$ & $\frac{1}{2}$ \\ \hline
\end{tabular}
\caption{Critical points and their physical properties.}
\label{tab:critical_points II}
\end{table}

\begin{table}[h!]
\centering
\begin{tabular}{|c|c|c|}
\hline
\textbf{Critical point} & \textbf{Eigenvalues} & \textbf{Stability} \\ \hline
$P_1$ & $\left(0,0,0,3,6,\dfrac{2(-2+3z)}{z}\right)$ & unstable \\ \hline
$P_2$ & $(0,0,-6,-3,-3,-3)$ & non-hyperbolic \\ \hline
$P_3$ & $\left(0,0,-3,-\dfrac{3}{2},3,\dfrac{9}{2}\right)$ & saddle point (unstable) \\ \hline
\end{tabular}
\caption{Eigenvalues and Stability.}
\label{tab:eigenvalues_stability II}
\end{table}
The detailed examination of the critical points, which specifies the existence conditions, stability nature, and cosmological parameters for the dynamical system (\ref{eqn:x2})-(\ref{eqn:Sigma2}) is summarized in Table \ref{tab:critical_points II} and \ref{tab:eigenvalues_stability II}.
\\

In the formulation of Connection Class II, an additional normalized connection
variable, $z=\gamma/H$, is introduced into the autonomous dynamical system. Unlike
Connection Class I, the affine connection contributes explicitly
to the cosmological dynamics through the nonmetricity scalar.
Consequently, the critical-point structure depends on the additional
connection degree of freedom as well as on the scalar-field and
anisotropy variables.

The critical point \(P_1\) represents an anisotropic, shear-dominated cosmological regime, characterized by a non-zero normalized shear variable \(\Sigma=1\), with
\[
w_{\mathrm{eff}}=1,
\qquad
q=2.
\]
This describes a stiff-like effective equation of state and
decelerated expansion. Its eigenvalue spectrum contains a positive
eigenvalue, indicating the existence of an unstable behavior.
Therefore, $P_1$ cannot represent a stable late-time attractor.

The critical point $P_2$ satisfies
\[
w_{\mathrm{eff}}=-1,
\qquad
q=-1,
\]
and represents a de Sitter solution. Its coordinates include the
additional connection variable $z$, indicating that the de Sitter
regime occurs within an extended phase space associated with
Connection Class II. This point is cosmologically significant
because it provides a candidate solution for describing late-time
accelerated expansion.

\begin{figure}[t]
	\includegraphics[scale=0.35]{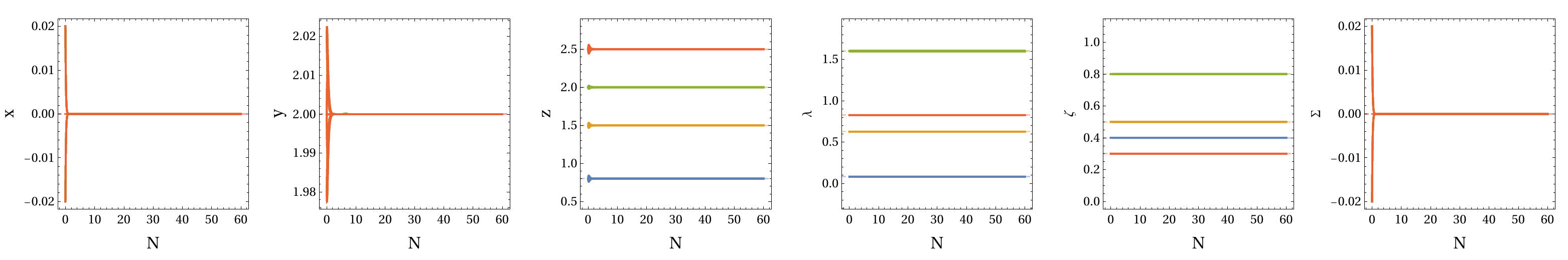}
	\caption{Projection of perturbations along $x ,y,z, \lambda,\zeta,\Sigma$ for critical point $P_2$ for $h_0=1, m=3$}
	\label{P2stability}
\end{figure}

\begin{figure}[htbp]
    \centering

    \begin{subfigure}{0.32\linewidth}
        \centering
        \includegraphics[width=\linewidth]{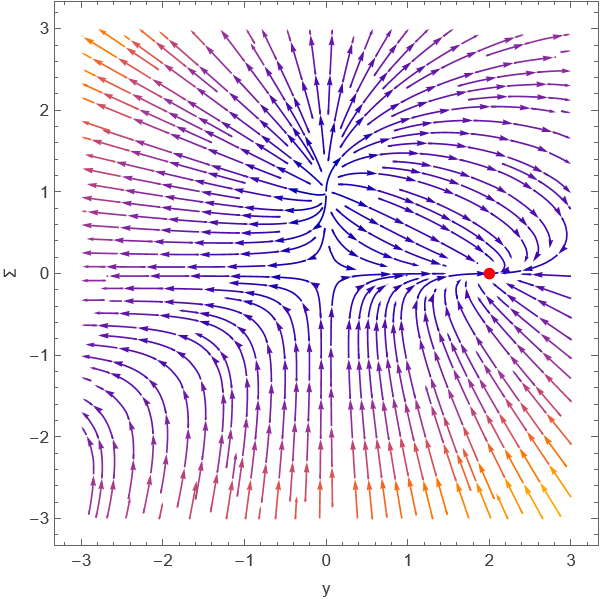}
        \caption{Phase-space portrait of the critical point $P_2$ for $y$ against $\Sigma$.}
        \label{fig:plot II_y vs summation}
    \end{subfigure}
    \hfill
    \begin{subfigure}{0.32\linewidth}
        \centering
        \includegraphics[width=\linewidth]{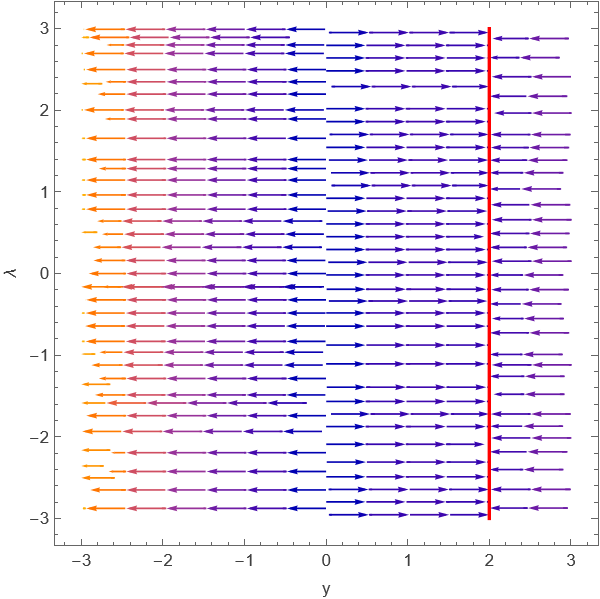}
        \caption{Phase-space portrait of the critical point $P_2$ for $y$ against $\lambda$.}
        \label{fig:plot II_y vs lambda}
        \end{subfigure}
    \hfill
    \begin{subfigure}{0.32\linewidth}
        \centering
        \includegraphics[width=\linewidth]{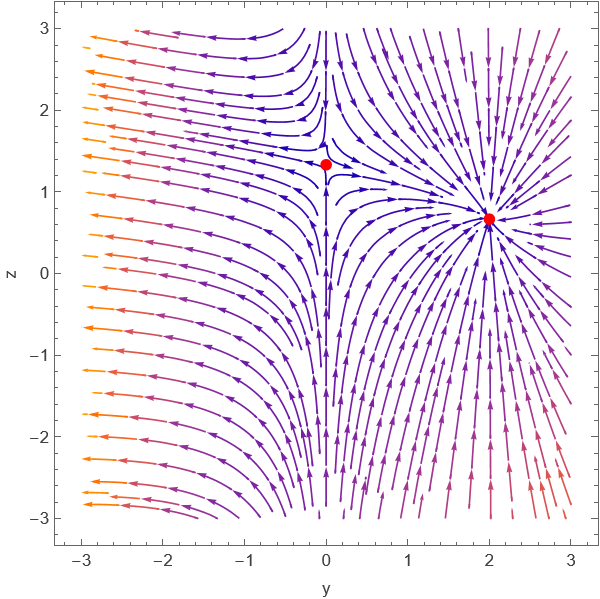}
        \caption{Phase-space portrait of the critical point $P_2$ for $y$ against $z$.}
        \label{fig:plot II_y vs z}
    \end{subfigure}
    
\caption{Phase-space portraits of critical point $P_2$, for $h_0=1$.}
\label{P2 plots_con2}

\end{figure}

\begin{figure}[htbp]
    \centering 
    \includegraphics[width=0.5\linewidth]{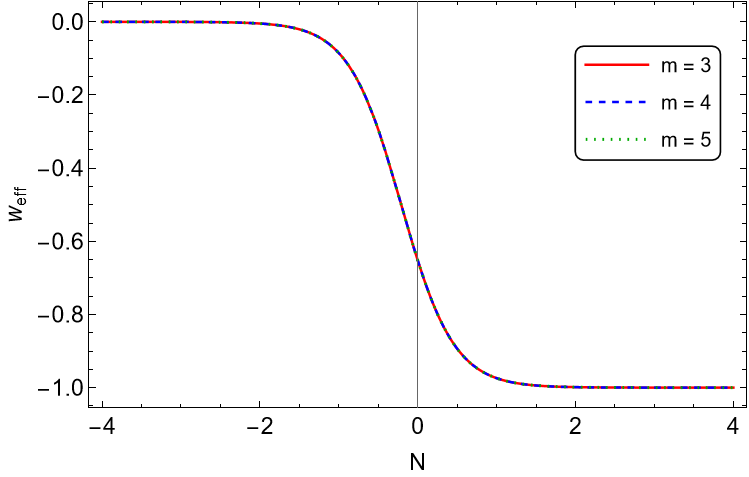}
    \caption{Evolution of the equation of state parameter $w_{\text{eff}}$ of the dynamical system (\ref{eqn:x2})-(\ref{eqn:Sigma2}) for different values of $m$, with initial conditions ($x[0]=10^{-20}, y[0]=2.3\times 10^{-5}, z[0]=2.3, \lambda[0]=10^{-2}, \zeta[0]=1.1, \Sigma[0]=10^{-5}$) for $h_0=1$.}
    \label{fig:Weff2 plot_con2}
\end{figure}

The eigenvalues reported for $P_2$ are
\[
\mu_i=\{0,0,-6,-3,-3,-3\}.
\]
The negative eigenvalues indicate decaying perturbation modes,
whereas the zero eigenvalues prevent the complete stability
classification of the point through linear analysis alone.
Accordingly, $P_2$ is non-hyperbolic.  In
order to confirm the stability behavior of this point, we use the numerically perturbed method; it is evident from Fig.~\ref{P2stability}  that the phase space
trajectories approach $x = 0$, $y = 2$ and $\Sigma = 0$ respectively
as $N\rightarrow\infty$. Further, Fig.~\ref{P2stability} shows that trajectories starting from any values of $z$, $\zeta$ and the corresponding coordinate $\lambda$ remain almost constant. From the behavior of the perturbed system near $P_2$, we conclude that $P_2$ is stable. Thus, $P_2$ represents a stable
late-time attractor de Sitter solution. This can be further verified from the 2D phase portrait corresponding to different axes as given in  Fig.~\ref{P2 plots_con2}. The qualitative evolution of the equation of state parameter $w_{\rm eff}$ is also provided in Fig.~\ref{fig:Weff2 plot_con2}.

The critical point $P_3$ is characterized by
\[
w_{\mathrm{eff}}=0,
\qquad
q=\frac{1}{2}.
\]
These values describe dust-like effective expansion during a
decelerating epoch. The reported stability classification identifies $P_3$ as a saddle point (unstable), indicating that trajectories may approach it along
some directions and depart along others. It represents a transient matter-like cosmological epoch.

Overall, in the framework of Connection Class II, the system admits both a dust-like critical point and a de Sitter critical point in addition to the shear-dominated
solution. The presence of the connection variable modifies the
critical-point structure and allows the affine-connection
contribution to be incorporated explicitly into the dynamical
analysis. However, as in Connection Class I, the only stable late-time de Sitter solution we obtained is given by $P_2$.


\subsubsection{Analysis at infinity}

Since our dynamical variables are not constrained, we can examine the existence of critical points at infinity by introducing the Poincaré variables, which can be given as follows:
\begin{equation}
x = \frac{X}{\rho}, \qquad
y = \frac{Y}{\rho}, \qquad
z = \frac{Z}{\rho}, \qquad
\Sigma = \frac{K}{\rho} .
\end{equation}
where $\rho = \sqrt{1-X^2-Y^2-Z^2-{K}^2}$.
 We define the new independent variable $dt = \sqrt{1-X^2-Y^2-Z^2-{K}^2}dT$, where $ X^2 \leq 1$,
$Y^2 \leq 1$, $Z^2 \leq 1$, and ${K}^2 \leq 1$
with the constraint $1-X^2-Y^2-Z^2-{K}^2 \geq 0$.  \\

The dynamical system (\ref{eqn:x2})--(\ref{eqn:Sigma2}) at infinity becomes

\begin{align}
\frac{dX}{dT}
&= J_1\left(X,Y,Z,K,\lambda,\zeta;m,h_0\right)  ,
\end{align}

\begin{align}
\frac{dY}{dT}
&= J_2\left(X,Y,Z,K,\lambda,\zeta;m,h_0\right)  ,
\end{align}

\begin{align}
\frac{dZ}{dT}
&= J_3\left(X,Y,Z,K,\lambda,\zeta;m,h_0\right)  ,
\end{align}

\begin{align}
\frac{d\lambda}{dT}
&= J_4\left(X,Y,Z,K,\lambda,\zeta;m,h_0\right)  ,
\end{align}

\begin{align}
\frac{d\zeta}{dT}
&= J_5\left(X,Y,Z,K,\lambda,\zeta;m,h_0\right)  ,
\end{align}

\begin{align}
\frac{d{K}}{dT}
&= J_6\left(X,Y,Z,K,\lambda,\zeta;m,h_0\right)  .
\end{align}

The effective equation of state parameter in terms of these new variables is expressed as 
\begin{equation}
w_{\rm eff} = \frac{6\rho K - 6XZ + 4\sqrt{6}\rho X\zeta + 6h_0 X^2 - 3\rho Y}{6\rho^2}  .
\end{equation}

And also, the deceleration parameter is given as
\begin{equation}
q = \frac{2\rho^2 + 6\rho K - 6XZ + 4\sqrt{6}\rho X\zeta + 6h_0 X^2 - 3\rho Y}{4\rho^2}.
\end{equation}

\footnotetext{The symbolic notations $J_1,J_2,J_3,J_4,J_5,J_6$ are used; detailed calculations are provided in Appendix \ref{Appendix B}}

\begin{table}[h!]
\centering
\renewcommand{\arraystretch}{1.6} 
\begin{tabular}{|c|c|c|c|c|c|}
\hline
\textbf{Critical point} & $(X, Y, Z, \lambda, \zeta, K)$ & \textbf{Existence} & $w_{\text{eff}}$ & $q$ & \textbf{Stability} \\
\hline
$B_{1\pm}$ & $\left(0, \pm\dfrac{2\sqrt{1-Z^2}}{\sqrt{5}}, Z, \lambda, \zeta, \pm\dfrac{\sqrt{1-Z^2}}{\sqrt{5}}\right)$ & $Z^2 \le 1$ & $0$ & $\frac{1}{2}$ & unstable \\
\hline
$B_{2\pm}$ & $\left(0, Y, 0, \lambda, \zeta, \pm\sqrt{1-Y^2}\right)$ & $Y^2 \le 1$ & $\pm\infty$ & $\pm\infty$ & unstable \\
\hline
$B_{3}$ & $(0, 0, -1, \lambda, \zeta, 0)$ & Always & $0$ & $\frac{1}{2}$ & unstable \\
\hline
$B_{4}$ & $(0, -1, 0, \lambda, \zeta, 0)$ & Always & $\infty$ & $\infty$ & unstable \\
\hline
$B_{5}$ & $(0, 0, 0, \lambda, \zeta, 1)$ & Always & $\infty$ & $\infty$ & unstable \\
\hline
$B_{6}$ & $(0, 1, 0, \lambda, \zeta, 0)$ & Always & $-\infty$ & $-\infty$ & unstable \\
\hline
$B_{7}$ & $(0, 0, 1, \lambda, \zeta, 0)$ & Always & $0$ & $\frac{1}{2}$ & unstable \\
\hline
\end{tabular}
\caption{Critical points and their physical properties.}
\label{tab:critical_points_infinity2}
\end{table}

The dynamical analysis at infinity reveals that the critical points $B_{2\pm}$, $B_{4}$, $B_{5}$, and $B_{6}$ represent extreme singularities such as a Big Rip or Big Crunch characterized by $w_{\rm eff}=\pm\infty$ and $q=\pm\infty$ as mentioned in Table \ref{tab:critical_points_infinity2}. Furthermore, the points $B_{1\pm}$, $B_{3}$ and $B_{7}$ correspond to a matter-dominated cosmological epoch exhibiting decelerated expansion of Universe, with  $w_{\rm eff}=0$ and $q=\frac{1}{2}$.







\section{Conclusion}
In this work, we have investigated the cosmological dynamics of a non-minimally coupled scalar-non-metricity theory of gravity in the presence of spatial anisotropy, described by a Bianchi Type-I metric. Adopting an exponential scalar potential $U(\phi) = U_0 e^{\alpha\phi}$ and a power-law coupling function $f(\phi) = b\phi^m$, we conducted a dynamical systems analysis contrasting the formulation with Connection Class~I against the formulation which is obtained in Connection Class~II. We began by deriving the modified Friedmann-like equations, scalar-field equations, and shear evolution relations, and subsequently introduced $H$-normalized dimensionless variables to construct autonomous dynamical systems for both connection classes. For each formulation, we carried out a thorough critical point analysis in both the finite regime and the asymptotic regime at infinity via Poincar\'e compactification, evaluating the existence conditions, local stability eigenvalues, effective equation-of-state parameter $w_{\text{eff}}$, and deceleration parameter $q$.  \\ 

For Connection Class~I, the affine connection does not introduce extra dynamical terms into the non-metricity scalar; the finite phase-space analysis reveals six families of critical points. The points $P_1$, $P_2$, and $P_5$ admit non-vanishing normalized shear ($\Sigma \neq 0$), representing anisotropic shear-dominated ($w_{\text{eff}} = 1, q = 2$), interactive scalar-shear, and anisotropic phantom-like ($w_{\text{eff}} = -3, q = -4$) regimes, respectively, all of which exhibit linear instability. The isotropic sector contains unstable scalar-kinetic branches $P_{4\pm}$, a non-hyperbolic saddle point $P_3$ ($w_{\text{eff}} = 0, q = 1/2$) corresponding to a transient dust-dominated epoch, and an isotropic stable de~Sitter solution $P_6$ ($w_{\text{eff}} = -1, q = -1$). At infinity, the compactified system yields fourteen families of critical points ($A_{1\pm}$ through $A_{14}$), nearly all of which are unstable saddle-like points associated with asymptotic Big Rip or Big Crunch singularities ($w_{\text{eff}} = \pm\infty, q = \pm\infty$), except the points $A_{5}$ and $A_{11}$ represent a decelerated Universe dominated by dust-like matter
($w_{\rm eff} = 0$, $q = \frac{1}{2}$).  \\

For Connection Class~II, the affine connection introduces an additional normalized dynamical degree of freedom, $z = \gamma/H$, which couples directly to the derivatives of the non-minimal coupling function $f(\phi)$ and explicitly modifies the background field equations. In the finite regime, the dynamical system admits three distinct critical points. The point $P_1$ represents an unstable, anisotropic shear-dominated stiff-fluid regime ($\Sigma = 1, w_{\text{eff}} = 1, q = 2$). The point $P_3$ describes an isotropic, decelerating dust-dominated epoch ($w_{\text{eff}} = 0, q = 1/2$) characterized by a fixed non-vanishing connection variable ($z = 4/3$), behaving as a saddle point. Most notably, the critical point $P_2$ yields an isotropic stable de~Sitter solution ($w_{\text{eff}} = -1, q = -1$) embedded within the extended connection phase space. In the infinite regime, the analysis identifies seven families of unstable critical points ($B_{1\pm}$ through $B_7$), where $ B_{2\pm}, B_{4}, B_{5}$, and $B_{6}$ correspond to extreme Big Rip or Big Crunch singularities, whereas $B_{1\pm}$,$B_3$ and $B_7$ represent unstable matter-dominated decelerating states ($w_{\text{eff}} = 0, q = 1/2$).  \\

In conclusion, 
both formulations admit early anisotropic shear-dominated phases, transient matter-dominated epochs, and candidate isotropic de~Sitter states capable of driving late-time acceleration; the connection class II enriches the phase space through its additional geometric degree of freedom. Further investigations incorporating observational constraints from late-time cosmological probes and Cosmic Microwave Background (CMB) anisotropy bounds will be essential to place stringent limits on the connection parameters and assess the full phenomenological viability of anisotropic scalar-non-metricity models.


\section{Appendix}

\appendix

\section{Dynamical System Equations at infinity for Connection I} \label{Appendix A}
The cosmological field equations for the Connection I, within the compactified
dimensionless variables are as follows.
\begin{equation}
\begin{aligned}
\frac{dX}{dT}
={}&
-\frac{1}{4}\left(1-X^2-Y^2-K^2\right)\Bigg\{3h_0^{2}X^5\left(Y-2K+2(1+h_0)\rho\right)-3X\left(-1+Y^2+K^2\right)\Bigg[-2Y^3+Y\left(h_0^{2}-2K^2\right)
\\
&
-2\left(-h_0^{2}+2K^2\right)\left(-K+\rho\right)+4Y^2\left(K+\rho\right)\Bigg]+3X^3\Bigg[(2+h_0^{2})Y^3+4h_0^{2}K-2(2+h_0^{2})K^3-2h_0^{2}(2+h_0)\rho
\\
&
+2\left(2+h_0(2+h_0)\right)K^2\rho+Y\left(-2h_0^{2}(2+h_0^{2})K^2\right)+2Y^2\left(-(2+h_0^{2})K+\left(-2+h_0(2+h_0)\right)\rho\right)\Bigg]
\\
&
-2\sqrt{6}\,h_0(1+h_0)X^6\zeta+\sqrt{6}\,h_0\left(-1+Y^2+K^2\right)
\Bigg[-Y\rho\,\lambda+2Y^2\zeta+2\left(-1+K\left(K+\rho
\right)\right)\zeta\Bigg]
\\
&
-\sqrt{6}\,X^4\Bigg[-h_0Y\rho\,\lambda+2h_0\left(-3-2h_0+K\left((2+h_0)K+\rho\right)\right)\zeta+2Y^2\left(2\lambda
+\left(2+h_0(2+h_0)\right)\zeta\right)\Bigg]
\\
&
+\sqrt{6}\,X^2\Bigg[h_0Y^3\rho\,\lambda+h_0Y\rho\left(-2+K^2\right)\lambda+2h_0\Bigg(-3-h_0+K\Bigg[2\rho+K\left(4+h_0-K\left(K+\rho
\right)\right)\Bigg]\Bigg)\zeta
\\
&
-2Y^4\left(2\lambda+(2+h_0)\zeta\right)+Y^2\Bigg[-4(-1+K^2)\lambda
+2\Bigg(2+h_0(4+h_0)-K\left(2(1+h_0)K+h_0\rho\right)\Bigg)\zeta\Bigg]
\Bigg]
\Bigg\}  ,
\end{aligned}
\tag{B1}
\end{equation}

\begin{equation}
\begin{aligned}
\frac{dY}{dT}
={}&
\frac{1}{4}Y
\left(-1+X^2+Y^2+K^2\right)\Bigg\{6Y^5-12\left(K+\rho\right)
+Y^3\Bigg[3(2+h_0^{2})X^2+12(-1+K^2)+h_0X\sqrt{6}\rho\,\lambda\Bigg]
\\
&
+Y(-1+X^2+K^2)\Bigg[6(-1+K^2)+h_0X\left(3h_0X+\sqrt{6}\rho\,\lambda
\right)\Bigg]-2Y^4\Bigg[6K+6\rho+\sqrt{6}X\left(2\lambda+(2+h_0)\zeta\right)\Bigg]
\\
&
-2Y^2\Bigg[12K^3-12\rho-3\left(-2+h_0(2+h_0)\right)X^2\rho
+2\sqrt{6}XK^2\left(\lambda+(1+h_0)\zeta\right)-2\sqrt{6}X
\left(2\lambda+(2+h_0)\zeta\right)
\\
&
+\sqrt{6}X^3\left(2\lambda+\left(2+h_0(2+h_0)\right)\zeta\right)+K
\Bigg(-12+3(2+h_0^{2})X^2+h_0\sqrt{6}X\rho\,\zeta\Bigg)\Bigg]
\\
&
+2\Bigg[3h_0^{2}X^4\left(-K+(1+h_0)\rho\right)+3X^2\Bigg[(2+h_0^{2})K-(2+h_0^{2})K^3+\left(2-h_0(2+h_0)\right)\rho
\\
&
+\left(2+h_0(2+h_0)\right)K^2\rho\Bigg]+6K^3\left(2+K\left(-K+\rho
\right)\right)-\sqrt{6}h_0(1+h_0)X^5\zeta
\\
&
+\sqrt{6}X(-1+K^2)\Bigg[2\lambda+\left(2+h_0-h_0K\left(K+\rho
\right)\right)\zeta\Bigg]+\sqrt{6}X^3\Bigg[2\lambda+\Bigg(2+h_0(2+h_0)
\\
&
-h_0K\left((2+h_0)K+\rho\right)\Bigg)\zeta\Bigg]\Bigg]\Bigg\}  ,
\end{aligned}
\tag{B2}
\end{equation}

\begin{equation}
\begin{aligned}
\frac{d\lambda}{dT}=
\sqrt{\frac{3}{2}} 
\lambda X 
\zeta  ,
\end{aligned}
\tag{B3}
\end{equation}

\begin{equation}
\begin{aligned}
\frac{d\zeta}{dT}=
\sqrt{\frac{3}{2}} X 
\left(\frac{m-2}{m}\right) 
\zeta^2  ,
\end{aligned}
\tag{B4}
\end{equation}

\begin{equation}
\begin{aligned}
\frac{dK}{dT}
={}&
-\frac{1}{4}K\left(-1+X^2+Y^2+K^2\right)\Bigg\{-6Y^5+12
\left(K-\rho\right)-Y^3\Bigg[3(2+h_0^{2})X^2+12(-1+K^2)
+\sqrt{6}\,h_0X\rho\,\lambda\Bigg]
\\
&
-Y(-1+X^2+K^2)\Bigg[6(-1+K^2)+h_0X\left(3h_0X+\sqrt{6}\rho\,\lambda
\right)\Bigg]+2\Bigg[-6K^2(-2+K^2)\left(-K+\rho\right)
\\
&
-3h_0^{2}X^4\left(-K+(1+h_0)\rho\right)+3X^2(-1+K^2)\Bigg[(2+h_0^{2})K
-\left(2+h_0(2+h_0)\right)\rho\Bigg]+\sqrt{6}\,h_0(1+h_0)X^5\zeta
\\
&
+\sqrt{6}\,h_0X(-1+K^2)\left[-1+K\left(K+\rho\right)\right]\zeta
+\sqrt{6}\,h_0X^3\left[-2-h_0+K\left((2+h_0)K+\rho\right)
\right]\zeta\Bigg]
\\
&
+2Y^4\Bigg[6K+6\rho+\sqrt{6}X\left(2\lambda+(2+h_0)\zeta
\right)\Bigg]+2Y^2\Bigg[12K^3+2\sqrt{6}XK^2\left(\lambda+(1+h_0)\zeta\right)
\\
&
+K\Bigg(-12+3(2+h_0^2)X^2+\sqrt{6}\,h_0X\rho\,\zeta\Bigg)
+X\Bigg[-3\left(-2+h_0(2+h_0)\right)X\rho
\\
&
-2\sqrt{6}\left(\lambda+\zeta+h_0\zeta\right)+\sqrt{6}X^2
\left(2\lambda+\left(2+h_0(2+h_0)\right)\zeta\right)\Bigg]\Bigg]
\Bigg\}  .
\end{aligned}
\tag{B5}
\end{equation}

\section{Dynamical System Equations at infinity for Connection II} \label{Appendix B}
The cosmological field equations for the Connection II, within the compactified
dimensionless variables are as follows.

\begin{equation}
\begin{aligned}
\frac{dX}{dT}
={}& 
\frac{X}{4 m\zeta} \Biggl[12 m Y^4 \zeta + Y^3 \bigl(4 m Z \lambda + 6 m \rho \zeta\bigr) 
\\
& 
+ m Y \Bigl(4 Z^3 \lambda + 4 Z (-1 + X^2 + K^2) \lambda + 3 Z^2 \rho \zeta + 3 \rho (-1 + X^2 + 2 K^2) \zeta\Bigr) 
\\
& 
+ \zeta \Biggl( -6 (1 + h_0) m X^4 + 2 m \Bigl( -3 Z^4 + 4 Z^3 (-K + \rho) + 4 Z (-1 + K^2) (-K + \rho) 
\\
& 
- 3 (-1 + 2 K^2) \bigl(-1 + K(K + \rho)\bigr) - 3 Z^2 \bigl(-2 + K(3 K + \rho)\bigr) \Bigr) 
\\
& 
+ 2 X^2 \Bigl(-3 (2 + h_0) m Z^2 + 4 Z \bigl(-m K + (2 h_0 (-1 + m) + m) \rho\bigr) 
\\
& 
+ 3 m \bigl(2 + h_0 - K((3 + 2 h_0) K + \rho)\bigr) \Bigr) 
+ \sqrt{6}\, X^3 \bigl(3 m Z + 2 (-2 + m) \rho\bigr) \zeta 
\\
&
+ \sqrt{6}\, X \bigl(3 m Z^3 - 2 (-2 + m) \rho - 4 m Z^2 \rho + 3 m Z (-1 + 2 K^2)\bigr) \zeta \Biggr) 
\\
& 
- 2 m Y^2 \zeta \Bigl( 3 - 3 Z^2 + 6 K \rho + 4 Z (K - \rho) + X \bigl((-3 + 6 h_0) X + \sqrt{6}\, (-3 Z \zeta + 2 \rho (\lambda + \zeta))\bigr) \Bigr) \Biggr] ,
\end{aligned}
\tag{C1}
\end{equation}

\begin{equation}
\begin{aligned}
\frac{dY}{dT}
={}& 
\frac{Y}{4 m\zeta} \Biggl[12 m Y^4 \zeta + Y^3 \bigl(4 m Z \lambda + 6 m \rho \zeta\bigr) 
\\
& 
+ m Y \Bigl(4 Z^3 \lambda + 4 Z (-1 + X^2 + K^2) \lambda + 3 Z^2 \rho \zeta + 3 \rho (-2 + X^2 + 2 K^2) \zeta\Bigr) 
\\
& 
+ \zeta \Biggl( -6 (1 + h_0) m X^4 + 2 m \Bigl( -3 Z^4 + 4 Z^3 (-K + \rho) + 4 Z (-1 + K^2) (-K + \rho) 
\\
& 
- 6 (-1 + K^2) \bigl(1 + K(K + \rho)\bigr) - 3 Z^2 \bigl(1 + K(3 K + \rho)\bigr) \Bigr) 
\\
& 
+ 2 X^2 \Bigl( -3 (2 + h_0) m Z^2 + 4 Z \bigl(-m K + (2 h_0 (-1 + m) + m) \rho\bigr) 
\\
& 
- 3 m \bigl(1 - 2 h_0 + K ((3 + 2 h_0) K + \rho)\bigr) \Bigr) 
+ \sqrt{6}\, X^3 \bigl(3 m Z + 2 (-2 + m) \rho\bigr) \zeta 
\\
& 
+ \sqrt{6}\, m X \Bigl(3 Z (-2 + Z^2 + 2 K^2) \zeta + 4 \rho (\lambda + \zeta - Z^2 \zeta)\Bigr) \Biggr) 
\\
& 
- 2 m Y^2 \zeta \Bigl( 12 - 3 Z^2 + 6 K \rho + 4 Z (K - \rho) + X \bigl((-3 + 6 h_0) X + \sqrt{6}\, (-3 Z \zeta + 2 \rho (\lambda + \zeta))\bigr) \Bigr) \Biggr] ,
\end{aligned}
\tag{C2}
\end{equation}

\begin{equation}
\begin{aligned}
\frac{dZ}{dT}
={}& 
\frac{1}{4 m \zeta} \Biggl[6 m Y^5 Z \zeta + m Y (-1 + X^2 + Z^2 + K^2) \Bigl(-4 (-1 + Z^2) \rho \lambda 
\\
& 
+ 3 Z (-1 + X^2 + Z^2 + 2 K^2) \zeta\Bigr) 
+ m Y^3 \Bigl(-4 (-1 + Z^2) \rho \lambda + 3 Z \bigl(3 (-1 + X^2 + Z^2) + 4 K^2\bigr) \zeta\Bigr) 
\\
& 
+ \zeta \Biggl( 2 X^4 \Bigl(-4 (2 h_0 (-1 + m) + m) + 4 (2 h_0 (-1 + m) + m) Z^2 + 3 m Z \bigl(-K + (1 + h_0) \rho\bigr)\Bigr) 
\\
& 
+ 2 m (-1 + Z^2 + K^2) \Bigl(4 + 4 Z^4 + 3 Z^3 (-K + \rho) + 3 Z (-1 + 2 K^2) (-K + \rho) 
\\
& 
- 4 K (K + \rho) + 4 Z^2 \bigl(-2 + K (K + \rho)\bigr)\Bigr) 
\\
& 
+ 2 X^2 \Bigl(8 (h_0 (-1 + m) + m) + 8 (h_0 (-1 + m) + m) Z^4 - 8 (h_0 (-1 + m) + m) K^2 - 4 m K \rho 
\\
& 
+ 3 m Z^3 \bigl(-2 K + (2 + h_0) \rho\bigr) + 4 Z^2 \bigl(m K \rho + 2 (h_0 (-1 + m) + m) (-2 + K^2)\bigr) 
\\
& 
+ 3 m Z \bigl(-(2 + h_0) \rho + K (2 + K (-3 K + (3 + 2 h_0) \rho))\bigr)\Bigr) 
\\
& 
+ 2\sqrt{6}\, (-2 + m) X^5 Z \zeta - \sqrt{6}\, m X Z \Bigl(4 + 4 Z^4 - 4 K^2 + 3 Z^3 \rho + 4 Z^2 (-2 + K^2) + 3 Z \rho (-1 + 2 K^2)\Bigr) \zeta 
\\
& 
+ \sqrt{6}\, X^3 Z \Bigl(-2 (2 + m) Z^2 - 3 m Z \rho + 2 \bigl(2 + m + (-2 + m) K^2\bigr)\Bigr) \zeta \Biggr) 
\\
& 
- 2 Y^2 \zeta \Biggl( X^2 \Bigl(8 (h_0 (-1 + m) + m) - 8 (h_0 (-1 + m) + m) Z^2 + 3 m Z \bigl(3 K + (1 - 2 h_0) \rho\bigr)\Bigr) 
\\
& 
+ m \Bigl(-8 - 8 Z^4 + 4 K (2 K + \rho) + 3 Z^3 (3 K + \rho) 
- 3 Z (3 K - 4 K^3 + \rho) - 4 Z^2 \bigl(-4 + K (2 K + \rho)\bigr)\Bigr) \\
& 
+ \sqrt{6}\, X^3 Z \bigl(2 m \lambda + (2 + m) \zeta\bigr) 
+ \sqrt{6}\, m X Z \Bigl(2 (-1 + Z^2 + K^2) \lambda + (-4 + 4 Z^2 + 2 K^2 + 3 Z \rho) \zeta\Bigr) \Biggr) 
\\
& 
- 4 m Y^4 \zeta \Bigl(2 + Z \bigl(-2 Z + 3 K + 3 \rho + \sqrt{6}\, X (\lambda + \zeta)\bigr)\Bigr) \Biggr] ,
\end{aligned}
\tag{C3}
\end{equation}

\begin{equation}
\begin{aligned}
\frac{d\lambda}{dT}
={}&
\sqrt{\frac{3}{2}} 
\lambda X 
\zeta  ,
\end{aligned}
\tag{C4}
\end{equation}

\begin{equation}
\begin{aligned}
\frac{d\zeta}{dT}
={}&
\sqrt{\frac{3}{2}} X 
\left(\frac{m-2}{m}\right) 
\zeta^2  ,
\end{aligned}
\tag{C5}
\end{equation}

\begin{equation}
\begin{aligned}
\frac{dK}{dT}
={}& 
\frac{K}{4 m\zeta} \Biggl[12 m Y^4 \zeta + Y^3 \bigl(4 m Z \lambda + 6 m \rho \zeta\bigr) 
\\
& 
+ m Y \Bigl(4 Z^3 \lambda + 4 Z (-1 + X^2 + K^2) \lambda + 3 Z^2 \rho \zeta + 3 \rho (-2 + X^2 + 2 K^2) \zeta\Bigr) 
\\
& 
+ \zeta \Biggl( -6 (1 + h_0) m X^4 + 2 X^2 \Bigl(-3 (2 + h_0) m Z^2 - 3 m K \rho - 3 (3 + 2 h_0) m (-1 + K^2) 
\\
& 
+ 4 Z \bigl(-m K + (2 h_0 (-1 + m) + m) \rho\bigr)\Bigr) 
+ 2 m \Bigl(-3 Z^4 + 4 Z^3 (-K + \rho) + 4 Z (-1 + K^2) (-K + \rho) 
\\
& 
- 6 (-1 + K^2) \bigl(-1 + K (K + \rho)\bigr) - 3 Z^2 \bigl(-3 + K (3 K + \rho)\bigr)\Bigr) 
+ \sqrt{6}\, X^3 \bigl(3 m Z + 2 (-2 + m) \rho\bigr) \zeta 
\\
& 
+ \sqrt{6}\, m X Z \bigl(-6 + 3 Z^2 + 6 K^2 - 4 Z \rho\bigr) \zeta \Biggr) 
- 2 m Y^2 \zeta \Bigl(-3 Z^2 + 6 K \rho + 4 Z (K - \rho) 
\\
& 
+ X \bigl((-3 + 6 h_0) X + \sqrt{6}\, (-3 Z \zeta + 2 \rho (\lambda + \zeta))\bigr)\Bigr) \Biggr] .
\end{aligned}
\tag{C6}
\end{equation}



\end{document}